\documentclass[reprint,amsmath,amssymb,floatfix,aps, superscriptaddress]{revtex4-2}

\usepackage[version=3]{mhchem} % Formula subscripts using \ce{}
\usepackage{graphicx}
\usepackage{enumitem}
\usepackage{xcolor}
\usepackage[normalem]{ulem}
\usepackage[fontsize=10pt]{scrextend}
\usepackage{graphicx}
\usepackage{wrapfig}
\usepackage{framed}
\usepackage{color}
\usepackage{float}
\usepackage{multirow}
\usepackage{textgreek}
\usepackage{amsmath} 
\usepackage{soul}
\usepackage{booktabs}
\usepackage{longtable}
\usepackage{array}
\makeatletter

\newcommand*{\rom}[1]{\expandafter\@slowromancap\romannumeral #1@}
\makeatother

\begin{document}
\preprint{APS/123-QED}
%%%%%%%%%%%%%%%%%%%%%%%%%%%%%%%%%%%%%%%%%%%%%%%%%%
\title{Persistence dependent Upstream Rheotaxis in Chemically Active droplets}
%%%%%%%%%%%%%%%%%%%%%%%%%%%%%%%%%%%%%%%%%%%%%%%%%%
\author{Sobiya Ashraf}
\affiliation{Department of Chemical Engineering, Indian Institute of Technology Kanpur, Kanpur, India.}
\author{Rishabh Garg}
\affiliation{Department of Chemical Engineering, Indian Institute of Technology Kanpur, Kanpur, India.}
\author{Pawan Kumar}
\affiliation{Department of Chemical Engineering, Indian Institute of Technology Kanpur, Kanpur, India.}
\author{Santhan Chandragiri}
\affiliation{Department of Chemical Engineering, Indian Institute of Technology Kanpur, Kanpur, India.}
\affiliation{Department of Basic Science and Humanities, Maharana Pratap Engineering College, Kanpur, Uttar Pradesh, India}
\author{Dipin Pillai}
\affiliation{Department of Chemical Engineering, Indian Institute of Technology Kanpur, Kanpur, India.}
\author{Rahul Mangal}
\email{mangalr@iitk.ac.in}
\affiliation{Department of Chemical Engineering, Indian Institute of Technology Kanpur, Kanpur, India.}

%%%%%%%%%%%%%%%%%%%%%%%%%%%%%%%%%%%%%%%%%%%%%%%%%%%%%%%%%%%

\begin{abstract}
Rheotaxis is the ability of microswimmers to orient relative to an external flow. Upstream rheotaxis — where swimmers must both withstand fluid motion and actively adapt to adverse flow conditions — is a frequent phenomenon and one of the leading causes of microbial contamination in biomedical devices and infection of internal organs. Understanding the physical mechanisms that drive this behavior is therefore critical not only for microbiology but also for the design of synthetic microswimmers capable of mimicking or countering such transport. Active droplets are known to exhibit upstream rheotaxis under external flow, yet how this response depends on the interplay between the relative strength of self-propulsion and advection remains poorly understood. Here, we investigate the rheotactic behavior of micron-sized 4-cyano-4'-pentylbiphenyl (5CB) oil droplets in Newtonian and non-Newtonian fluids swimming with varying persistence. Droplets with moderate persistence display robust upstream rheotaxis, actively reorienting and swimming against the imposed flow. Droplets with higher persistence instead show initial-orientation-dependent rheotaxis, where the outcome hinges on the droplet's starting alignment relative to the flow. Droplets with lower persistence show markedly reduced responsiveness and are readily advected downstream even under weak flow. These findings reveal a persistence dependent transition between active reorientation and passive advection, offering fundamental insight into how self-propelled droplets sense and respond to flow gradients — and into the broader balance between advective transport and self-propulsion that governs rheotactic behavior.

\end{abstract}
%%%%%%%%%%%%%%%%%%%%%%%%%%%%%%%%%%%%%%%%%%%%%%%%%%%%%%%

\maketitle

\section{Introduction}

In recent decades, artificial microswimmers have emerged as a new frontier of soft-matter and active-matter physics, motivated by the challenge of engineering synthetic agents that reproduce the autonomous motility and adaptive responsiveness of motile microorganisms such as bacteria and spermatozoa \cite{bechinger2016active}. Beyond serving as tractable model systems for biophysical processes, these out-of-equilibrium agents are attractive for their futurstic application in targeted cargo delivery, non-invasive medicine, environmental remediation, and the bottom-up assembly of active micro-machinery. Unlike passive colloids, artificial microswimmers continuously extract energy from their local environment and convert it into mechanical work, so their dynamics are governed by non-equilibrium physics rather than simple Brownian diffusion.

To date, variety of synthetic microswimmers have been developed, most notably active Janus colloids (JCs). These particles possess broken surface symmetry, typically featuring a catalytic metallic coating (e.g., Platinum, Gold) on one hemisphere and an inert dielectric substrate (e.g., silica or polystyrene) on the other. Upon subjecting these JCs in suitable ambient conditions, these particles achieve self-propulsion by generating local physicochemical gradients, driving motion through a mechanism known as ``self-phoresis" \cite{anderson1989colloid}. Depending on the nature of the driving gradient, the propulsion mechanism is classified as ``self-diffuisiophoresis" \cite{howse2007self} in case of solute gradient, ``self-thermophoresis" \cite{jiang2010active} in case of temperature gradient, and ``self-electrophoresis" \cite{nourhani2015self} in case of ionic gradient. While JCs offer precise chemical tunability, their rigid, pre-defined asymmetry limits their design space. In contrast, active droplets represent a softer, more dynamic class of synthetic micro-swimmers. In these systems, considering the lack of inherent asymmetry, self-propulsion is spontaneously driven either by interfacial chemical reaction or micellar solubilization \cite{peddireddy2012solubilization} of the droplet phase within a surfactant-rich continuous medium \cite{dwivedi2022self, birrer2022we, herminghaus2014interfacial}. These processes induce Marangoni stress via interfacial tension gradients, leading to self-propulsion. Among the various propulsion strategies, micellar solubilization is one of the most widely employed owing to its simplicity. In this mechanism, when the surfactant concentration in the continuous phase exceeds the critical micelle concentration (CMC), surfactant molecules self-assemble into micelles, which solubilize the droplet. Specifically, molecules from the droplet partition into initially empty surfactant micelles in the surrounding bulk fluid. Since filled micelles occupy a larger volume than empty ones, this solubilization process depletes surfactant monomers from the droplet interface, giving rise to a spontaneous interfacial tension gradient. The resulting Marangoni stress drives an interfacial flow from regions of low surface tension to regions of high surface tension, propelling the droplet in the opposite direction through momentum conservation \cite{izri2014self}. As the droplet swims, it continuously encounters fresh, empty micelles at its leading edge, while leaving behind a wake enriched with filled micelles and depleted of empty micelles. The transport dynamics of active droplets are fundamentally governed by the competition between the advection of empty micelles and their diffusion, a relationship quantitatively captured by the Péclet number ($Pe$). Previous investigations have established that modulating the rate of solubilization, droplet radius or introducing molecular and macromolecular additives can significantly change $Pe$, thereby inducing distinct transitions in swimming behavior \cite{dwivedi2023mode, hokmabad2021emergence, izzet2019tunable}. Specifically, as $Pe$ increases, the observed trajectories evolve from smooth and persistent paths to increasingly stochastic and jittery motion. This macroscopic transition reflects a fundamental change in the droplet's hydrodynamic signature, which evolves from an asymmetric dipolar puller to a pusher configuration, and at even higher $Pe$, develops an additional symmetric quadrupolar non-propelling flow component \cite{morozov2019nonlinear}. Beyond modifying the dynamics of individual droplets, such changes in the swimming mode have also been shown to profoundly influence droplet–droplet interactions \cite{dwivedi2025chemical} and their emergent collective behavior \cite{ashraf2025emergence, thutupalli2018flow}. \

Over recent decades, active droplets have emerged as robust biomimetic platforms, successfully replicating an array of complex behaviors characteristic of biological microswimmers. They serve as versatile platform for investigating collective phenomena that closely resemble those exhibited by biological microswimmers. These include swarming and flocking, predator–prey dynamics, bacterial colony formation, chemotactic migration, aggregation, and intercellular communication \cite{nadell2008sociobiology, tang2020predator, meredith2020predator}. At individual swimmer level, the most significant among these is their inherent capacity for ``taxis"—the ability to sense and autonomously navigate along environmental gradients, whether physical or chemical in nature. When such navigation is directed by chemical concentration gradients, the phenomenon is termed ``chemotaxis''. In biological microorganisms, such as bacteria and spermatozoa, chemotactic sensing is a vital survival mechanism used to locate nutrients \cite{van2004chemotaxis}. Similarly, for synthetic active droplets, \citet{jin2017chemotaxis} demonstrated a comparable chemotactic response, wherein droplets preferentially migrated toward regions of higher surfactant concentration. Conversely, they avoid surfactant-depleted regions, which are enriched with oil-filled micelles, thereby displaying a form of ``negative chemotaxis''. In microscopic environments, such as confined microfluidic channels, external flow fields often subject microswimmers to steep velocity gradients, eliciting an ``upstream rheotactic'' response, wherein micro-swimmers fight the flow and migrate upstream. In some cases, depending on the exact nature of response to the imposed shear, microswimmers can also migrate cross-flow \cite{ranjan2020self} or demonstrate channel-wide oscillations \cite{dey2022oscillatory}. While upstream rheotaxis in bacteria and sperm is frequently attributed to flagellar mechanics or gravitactic coupling \cite{marcos2012bacterial}, it manifests in artifical micro-swimmers through the complex interplay between external shear and self-generated chemical gradient-driven activity \cite{palacci2015artificial, si2020self, ren2017rheotaxis}. For active droplets, the imposed flow field distorts the chemical wake and the symmetry of the interfacial stress distribution, driving the droplet to orient and migrate against the direction of the flow \cite{dwivedi2021rheotaxis}. Theoretically and numerically, the rheotactic behavior of both persistent and fluctuating squirmers has been investigated in microchannels, revealing that their response depends on several parameters, including the swimmer's propulsion strength, the flow strength, the channel confinement, and the swimmer's initial orientation and position. Depending on these factors, squirmers exhibit distinct dynamical states such as swinging, trapping, tumbling, and wandering \cite{valani2024active, zottl2012nonlinear}.

Despite these advances, existing rheotaxis studies have largely examined droplets at a fixed persistence. How the swimming mode and persistence of an active droplet shape its rheotactic response remains poorly understood. In this work, we address this gap by systematically investigating the rheotactic behaviour of micron-sized 5CB oil droplets swimming with systematically varied persistence, in both Newtonian and non-Newtonian ambient fluids. We find that droplets of moderate persistence display robust upstream rheotaxis, actively reorienting to swim against the imposed flow, whereas droplets of higher persistence show an initial-orientation-dependent response in which the outcome is instead set by the droplet's starting alignment relative to the flow. Droplets of lower persistence, by contrast, show markedly reduced responsiveness and are readily advected downstream even under weak flow. Beyond providing a physical picture of how self-propelled droplets sense and respond to flow gradients, these results speak to the broader competition between advective transport and self-propulsion that underlies rheotaxis-driven microbial contamination of biomedical devices and infection of internal organs.

\section{Materials and Methods}
%%%%%%%%%%%%%%%%%%%%%%%%%%%%%%%%%%%%%%%%%%%%%%%%
\begin{figure}[t]
  {\includegraphics[scale=0.52]{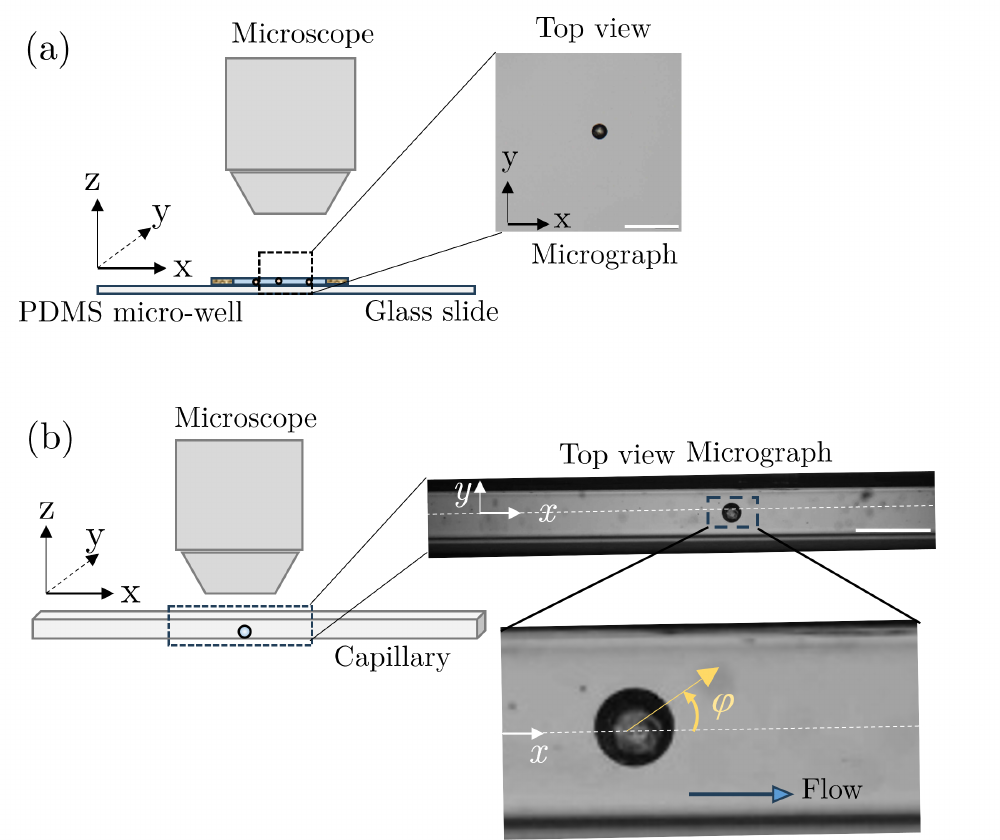}}
\linespread{1.0}
\caption{\small Schematic of the experimental setup and $x-y$ view of (a) micro-well setup, and (b) square capillary. Scale bars in (a) and (b) correspond to 200 $\mu$m and 500 $\mu$m length respectively and $\psi$ represents the absolute orientation with respect to flow direction.}
\label{figure1}
\end{figure}
%%%%%%%%%%%%%%%%%%%%%%%%%%%%%%%%%%%%%%%%%%%%%%%
To investigate the dynamics of active 5CB droplets in aqueous surfactant solutions in a quasi-2D geometry, a polydimethylsiloxane (PDMS) spacer ($25 \times 25 \times 0.5~\mathrm{mm}^3$) with a circular cavity of 10~mm in diameter is bonded to a clean glass slide. Microdroplets of 4-Cyano-4'-pentylbiphenyl (5CB, TCI Chemicals), with sizes ranging from $\sim$50–125 $\mu$m, are injected using a microinjector (FemtoJet 4i, Eppendorf) into the optical cavity filled with aqueous solution of tetradecyltrimethylammonium bromide (TTAB, 96 wt.\%, Loba Chemicals) at concentrations $C_{TTAB}$ ranging from 1.5 wt.\% to 6 wt.\%. Experiments are carried out by incorporating either a molecular additive, 80 wt.\% glycerol (Loba Chemicals), or a macromolecular additive, 1 wt.\% polyethylene oxide (PEO, 8000 kDa, Sigma-Aldrich), into a 6 wt.\% TTAB solution. Following injection, the cell is sealed with coverslip and mounted on an Olympus BX53 microscope as illustrated in the schematic in figure \ref{figure1}(a). For flow-based investigations, a square capillary with a $500 \times 500~\mu\text{m}^2$ cross-section is employed, as illustrated in the schematic in figure \ref{figure1}(b). To impose external flow, the square capillary is connected to a dual-channel syringe pump (Fusion 4000, Chemyx) equipped with a $500~\mu\text{L}$ gastight syringe (Hamilton). This setup generates a stable, pressure-driven flow while the outlet is maintained at atmospheric pressure and same hydrostatic level as that of the pump. The capillary is supplied with long silicon tubings at entry and exit to minimize the flow disturbances. The imposed flow rate is systematically varied across a range of $Q = 5~\mu\text{L\,h}^{-1}$ to $100~\mu\text{L\,h}^{-1}$, to probe the rheotactic response across several flow strengths. A Cartesian coordinate system is chosen such that the origin is at the centerline of the capillary and $x$ axis points in the direction of flow.

%%%%%%%%%%%%%%%%%%%%%%%%%%%%%%%%%%%%%%%%%%%%%%%%
\begin{figure*}[!htbp]
\includegraphics[scale=0.6]{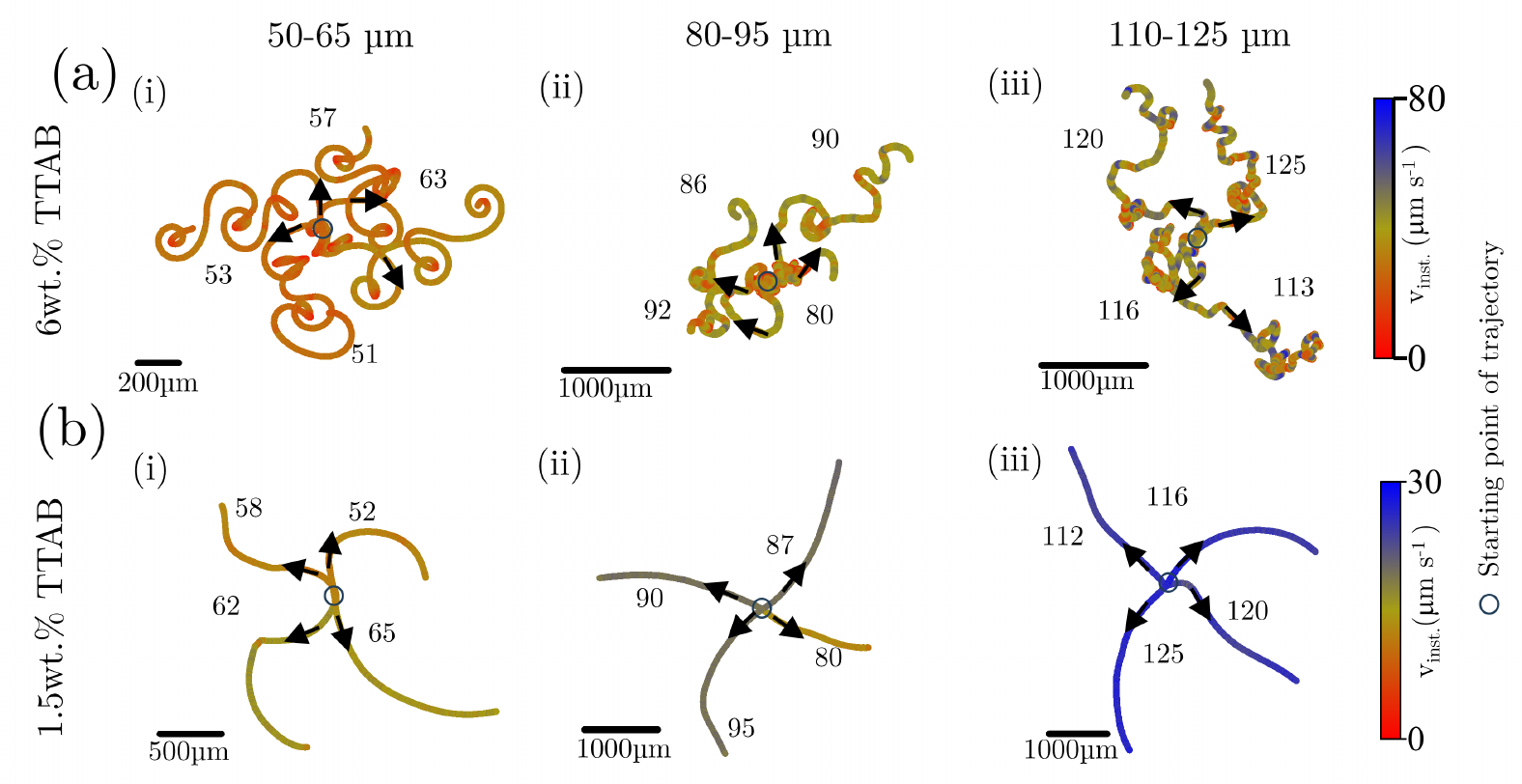}
\caption{\small Representative $x$–$y$ trajectories over $\Delta t = 120$ s of the centroids of 5CB swimming droplets of the indicated sizes in (a) 6 wt.$\%$ TTAB and (b) 1.5 wt.$\%$ TTAB aqueous solutions.}
\label{figure2}
\end{figure*}
%%%%%%%%%%%%%%%%%%%%%%%%%%%%%%%%%%%%%%%%%%%%%%%

The optical cells are thoroughly cleaned initially with 50 vol.$\%$ ethanol, followed by drying under nitrogen gas. High-resolution videos are captured at 4 frames/s in bright-field mode using a BFS-U3-70S7C-C FLIR camera. The resulting movies are processed to track the droplet center-of-mass coordinates ($x(t)$, $y(t)$) and determine temporal displacements. All measurements are performed at a controlled temperature of 25 $\pm$ 1 $^\circ$C. The droplet trajectories in the $x-y$ plane are analyzed using ImageJ software with the Trackmate \cite{ershov2022trackmate} and MultiTracker plugins.

To capture the flow field around the droplets, particle image velocimetry (PIV) is employed. Red fluorescent polystyrene microspheres (1.1 $\mu m$, Thermo Scientific) as tracers are dispersed in the aqueous TTAB solution (with and without additives). The optical cell is positioned on an inverted microscope, Olympus IX73, connected with a fluorescence illuminator, Olympus U-RFL-T (Mercury Burner USH-1030L), with a laser ($\lambda$ $\sim$ 560 nm) to excite the red dye molecules. The fluorescence videos are captured with an ORX-10G-71S7C-C FLIR camera attached to the microscope and monitored via SpinView software using constant exposure throughout the experiments.% For characterizing the chemical field around the droplets, 5CB droplets are doped with oil-soluble fluorescent dye (Nile Red, Sigma Aldrich), and then subjected to fluorescence microscopy to capture the distribution of the released chemical field from the active droplets.
The velocity vector flow field data around the droplets are determined using PIVlab, an open-source package in MATLAB \cite{thielicke2021particle}, and streamlines are plotted in Techplot360.

\section{Results and discussion}
\subsection{Dynamics in quiescent ambient medium}

%%%%%%%%%%%%%%%%%%%%%%%%%%%%%%%%%%%%%%%%%%%%%%%%
\begin{figure*}
    \centering
    \includegraphics[scale=0.32]{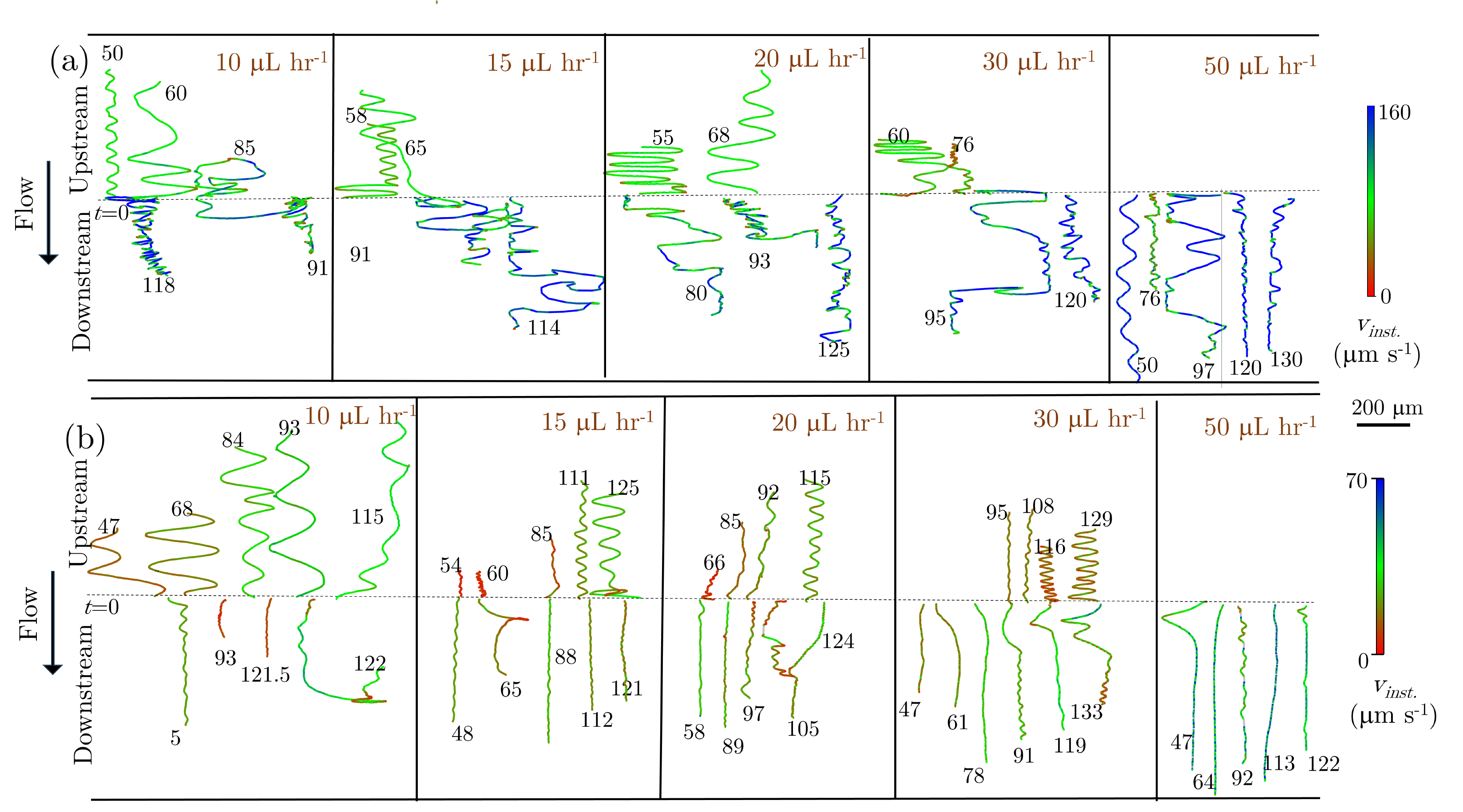}
    \caption{Representative trajectories of 5CB active droplets subjected to external flow in (a) 6 wt.\% TTAB aqueous solution and (b) 1.5 wt.\% TTAB aqueous solution. The dotted line in each panel (a,b) separates upstream (above) and downstream (below) droplet trajectories.}
    \label{figure3} 
\end{figure*}
%%%%%%%%%%%%%%%%%%%%%%%%%%%%%%%%%%%%%%%%%%%%%%%%%%%%%%

Experiments under quiescent conditions are conducted in quasi-2D optical cell by systematically varying the droplet diameter ($a$) across different continuous phases, which are modified by varying the concentration of the surfactant (TTAB) and the inclusion of PEO and glycerol as additives. The representative $x-y$ trajectories, captured for 120s duration, for different conditions are depicted in figure \ref{figure2}. Qualitatively, the droplets trajectories show different levels of persistence. As demonstrated in figure \ref{figure2}(a), for 6~wt.\% TTAB, the small to medium sized droplets demonstrate curling trajectories with low directional fluctuations. As the droplets size increases, the trajectories transition toward chaotic random motion manifesting jittery motion . For the case of 1.5~wt.\% TTAB, droplets across the entire investigated size range demonstrate persistent ballistic motion with minimal reorientation ( see figure \ref{figure2}(b)) consistent  with the previous reports \cite{izzet2020tunable}  . Furthermore, speed-based color coding of these trajectories and the droplet's average speed $v_0$ measured over $120$ s decreases with a decrease in both size and the TTAB concentration (see  supporting figure S1(a)). This observation is consistent with the established understanding of micellar solubilization based active droplets, where increased fuel (surfactant) availability or size typically enhances direction fluctuations, resulting in lower droplet propulsion \cite{dwivedi2023mode,suda2021straight}. 

To quantify the direction fluctuations in droplet trajectory, we compute the reorientation (or relaxation) timescale $\tau_{r}$ of the droplets by fitting the Velocity Autocorrelation Function (VACF) $C_{\mathbf{vv}}(\Delta t) \sim
\exp\left(-\frac{\Delta t}{\displaystyle \tau_r}\right)
\cos(\omega \Delta t)$, where  $\omega$ is the angular speed of the active droplets, characterizing any cyclic nature of the droplet trajectories \cite{wang2015enhanced}. From supporting figure S1(b), we observe that the temporal variation of VACF varies significantly with changes in droplet size and TTAB concentration. For 6 wt.\% TTAB, a faster decay is observed with increasing droplet size, resulting in a decrease in $\tau_r$ values . At small to intermediate sizes, the oscillatory decay arises from the nematic curling of the droplet trajectory \cite{kruger2016curling}. For 1.5 wt.\% TTAB, owing to the highly persistent trajectories across all sizes, the VACF exhibits minimal decay, resulting in larger values of $\tau_r$ . This increase in the $\tau_r$ values with lowering surfactant concentration is consistent with the earlier reports \cite{izzet2020tunable} wherein the authors reported a four orders of increase in the $\tau_r$ values over one decade of surfactant concentration drop. The persistence length ($L_p$) of droplet trajectories is calculated as $L_p = v_0 \tau_{r}$, where $v_0$ denotes the mean droplet velocity calculated over $120$s . To normalize the variations in $L_p$ with droplet size, we introduce a dimensionless parameter called the persistence number, which is defined as $Pr = \dfrac{L_p}{a}$, where $a$ represents the droplet diameter. The variation of $Pr$ with $a$, shown in  supporting figure~S1(c), reveals a strong dependence of $Pr$ on both droplet size and TTAB concentration. Notably, lowering the surfactant concentration increases $Pr$ by nearly two orders of magnitude . At 6~wt.\% TTAB, $Pr$ decreases markedly with increasing droplet size, from approximately 5 to 0.5. By contrast, at 1.5~wt.\% TTAB, the size dependence of $Pr$ is considerably weaker. This weak dependence agrees with the similar droplet dynamics observed across sizes, which the trajectories in Fig.~\ref{figure2}(b) also show. The system parameters and measured values are summarized in Supplementary Table~\ref{tab:parameters}.

\subsection{Droplet dynamics in flow}

%%%%%%%%%%%%%%%%%%%%%%%%%%%%%%%%%%%%%%%%%%%%%%%%
\begin{figure}
    \centering
    \includegraphics[width=01\linewidth]{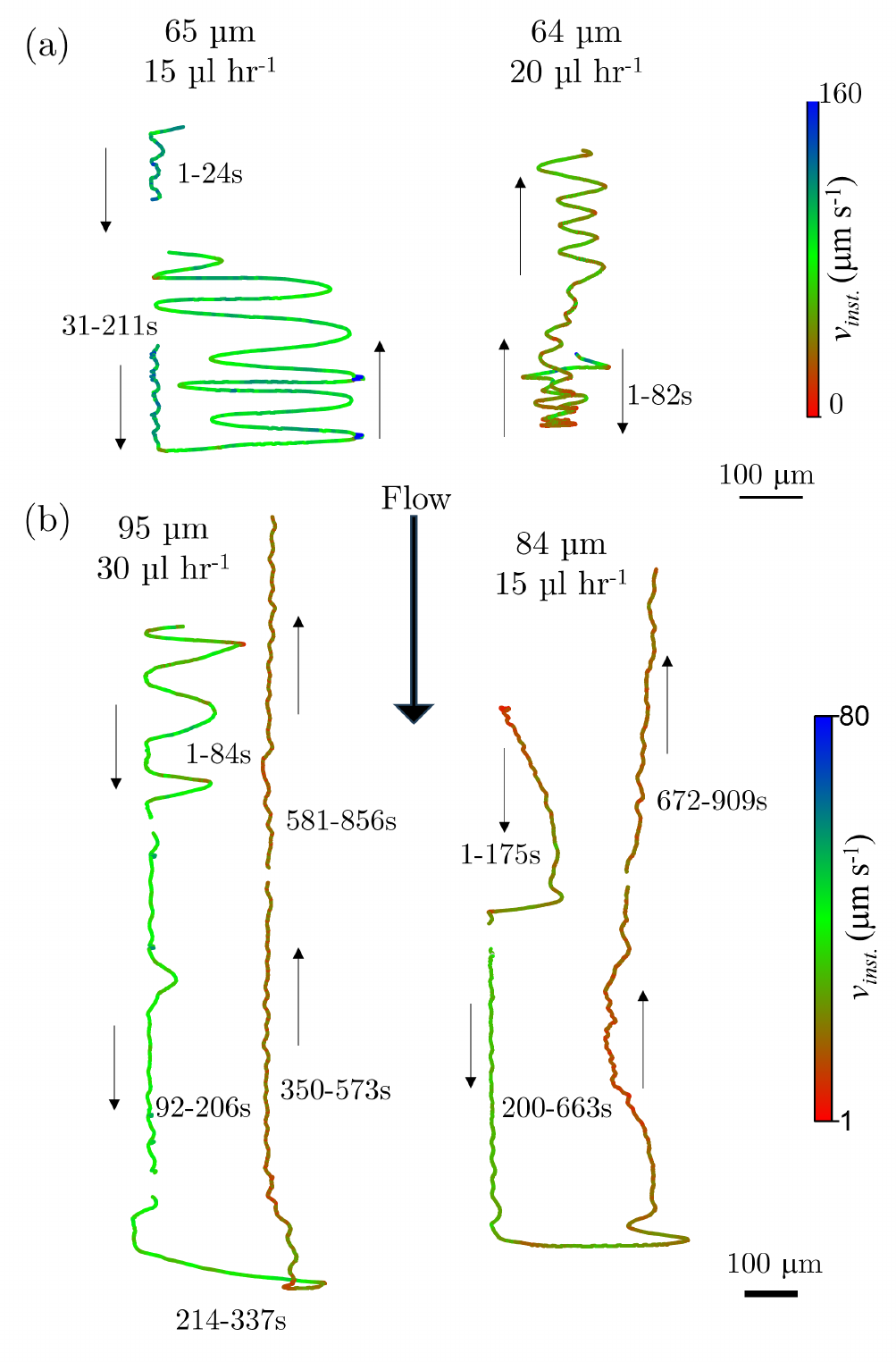}
    \caption{Representative trajectories demonstrating upstream reorientation events for active droplets in (a) 6 wt.\% TTAB aqueous solution, and (b) 1.5 wt.\% TTAB aqueous solution. $t$=0s corresponds to the onset of external flow. Light black arrows indicate the direction of motion of the droplet.}
    \label{figure4}
\end{figure}
%%%%%%%%%%%%%%%%%%%%%%%%%%%%%%%%%%%%%%%%%%%%%%%%%%%%%%

Next, we investigate the response of active 5CB droplets in an externally imposed flow within square capillaries. Trajectories were recorded over durations of $5\text{--}10$ min. In 6 wt.\% aqueous TTAB solution, as shown in figure~\ref{figure3}(a), at low flow rates ($Q \approx 10\text{--}15~\mu\mathrm{L\,h}^{-1}$), smaller droplets readily reorient against the imposed flow and exhibit robust upstream rheotaxis, whereas larger droplets are advected downstream, while displaying pronounced stochastic motion . With a modest increase in the flow rate ($Q \approx 20~\mu\mathrm{L\,h}^{-1}$), progressively larger droplets also undergo reorientation and begin to migrate upstream. At even higher flow rates ($Q > 40~\mu\mathrm{L\,h}^{-1}$), the imposed advection overwhelms the droplets' self-propulsion, causing all droplets, irrespective of their size, to drift downstream without exhibiting any discernible rheotactic response. Upon performing experiments at a lower TTAB concentration of 1.5~wt.\%, we observe that at higher flow rates ($Q \approx \text{50}~\mu\text{L\,h}^{-1}$), droplets—regardless of their size— drift downstream. However, at progressively lower flow rates,  larger droplets first, followed by smaller droplets at even lower values of $Q$, exhibit upstream rheotaxis (see figure \ref{figure3}(b). Interestingly, this behavior is strongly dependent on the initial orientation of the droplets; only those initially aligned against the imposed flow undergo upstream migration . Specifically, upstream migration is observed in approximately 70\% of the experiments, with about 7 out of every 10 trials resulting in successful rheotaxis. Consequently, the rheotactic response appears to be probabilistic rather than deterministic, which is atypical of conventional rheotaxis known for biological micro-organisms. 
When individual droplets were tracked over extended periods, by manually repositioning the microscope stage once they left the original field of view, most were observed to reorient and migrate upstream, sustaining upstream swimming for prolonged periods (figure ~\ref{figure4}). Others, however, did not reorient within the experimental observation time or the available channel length. Compared with droplets in 6~wt.\% TTAB, droplets in 1.5~wt.\% TTAB therefore exhibit a slower and less consistent reorientation response to the imposed flow. Within the accessible observation window, this gives rise to an apparently strongly orientation-dependent rheotactic response. We note, however, that this apparent dependence may be a consequence of the finite observation time: the characteristic reorientation timescale at 1.5~wt.\% TTAB is likely considerably longer than the experimentally accessible window, and, given sufficiently long tracking, all droplets may eventually reorient upstream. Verifying this hypothesis will require longer-duration experiments, for example in extended channels, and is left for future work. 

\begin{figure}
    \centering
    \includegraphics[scale=0.42]{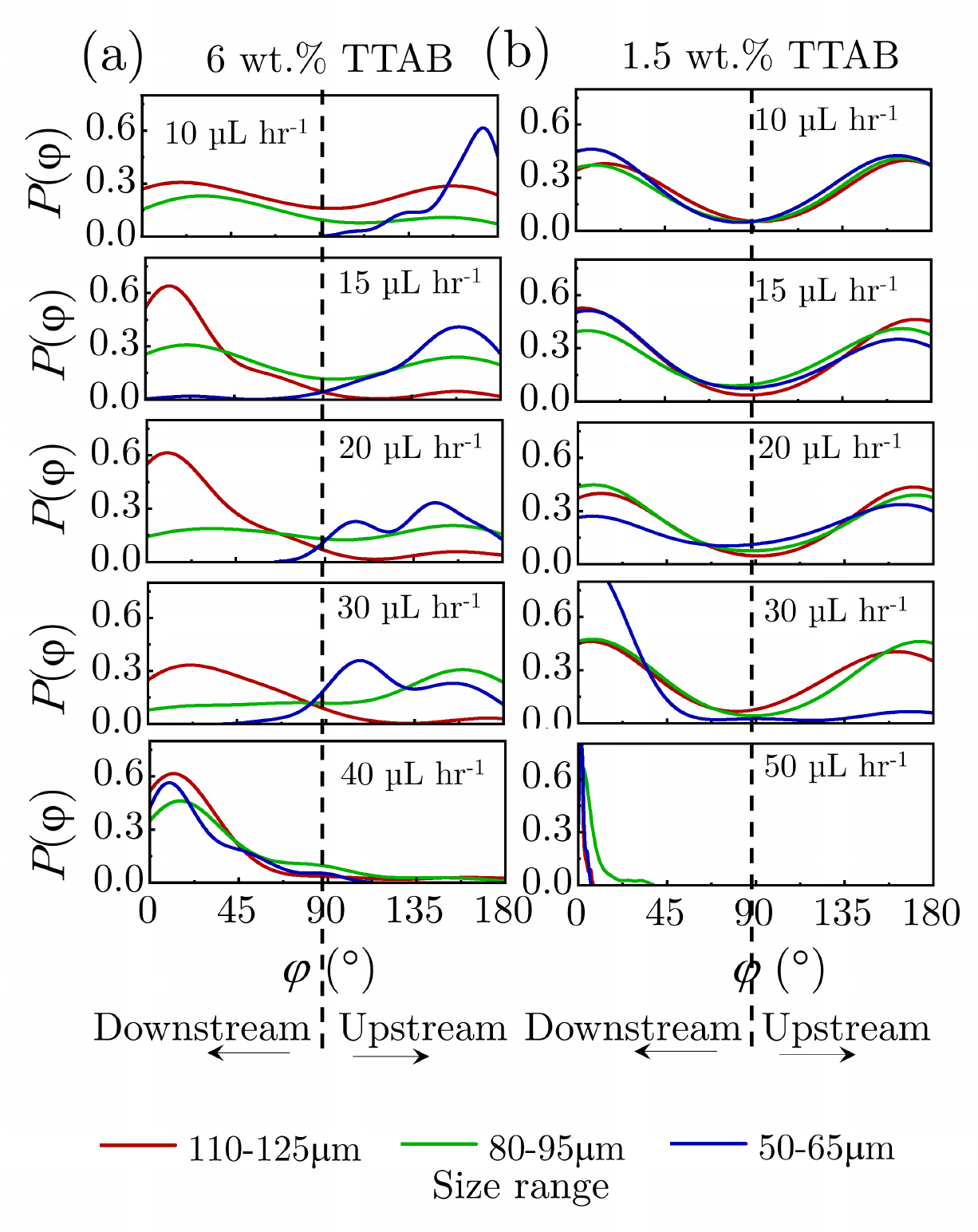}
    \caption{Probability distribution of droplet orientation $\varphi$ at diferent flow-rates for (a) 6 wt.\% TTAB aqueous solution, and (b) 1.5 wt.\% TTAB aqueous solution.}
    \label{figure5}
\end{figure}

While figure~\ref{figure3} shows a few representative trajectories, a statistically more robust characterization of the rheotactic response of the active droplets at both TTAB concentrations is obtained from the probability distribution $P(\varphi)$, cumulative across different droplet sizes (figure~\ref{figure5}). Here, $\varphi$ denotes the absolute instantaneous orientation of the droplet with respect to the $x$-axis (figure~\ref{figure1}(b)). For 6~wt.\% TTAB, at lower flow rates, smaller droplets predominantly exhibit upstream rheotaxis, as evidenced by a peak in $P(\varphi)$ for $\varphi > 90^{\circ}$ (see figure \ref{figure5}(a)), confirming the capability of these droplets to reorient and perform robust upstream rheotaxis. In contrast, the relatively flatter $P(\varphi)$ distribution for larger droplets reflects their random orientational behavior. With increasing flow rate, the distribution for smaller droplets shifts towards $\varphi < 90^{\circ}$, suggesting a downstream drift. The distribution for larger droplets also shifts in the same direction, indicating an overall poor tendency to perform upstream rheotaxis. For 1.5~wt.\% TTAB, $P(\varphi)$ exhibits bimodal peaks across most flow rates and droplet sizes (see figure \ref{figure5}(b)), confirming the droplets' tendency to perform initial direction-dependent upstream rheotaxis. At very high flow rates, as expected, all droplets drift downstream. A distinction from the 6 wt.\% TTAB case is that comparatively larger droplets are able to sustain upstream rheotaxis in 1.5~wt.\% TTAB. This trend is counterintuitive, since larger droplets swim faster in both systems in the absence of flow (see supporting figure S1(a)) and would therefore be expected to resist the external flow more effectively. Another common feature is the emergence of oscillatory motion during upstream migration, which we discuss later in Section F.

%%%%%%%%%%%%%%%%%%%%%%%%%%%%%%%%%%%%%%%%%%%%%%%%
%%%%%%%%%%%%%%%%%%%%%%%%%%%%%%%%%%%%%%%%%%%%%%%%%%%%%%

\subsection{Droplet dynamics in aqueous TTAB with PEO and glycerol as additives}
%%%%%%%%%%%%%%%%%%%%%%%%%%%%%%%%%%%%%%%%%%%%%%%%
\begin{figure}
    \centering
    \includegraphics[width=01\linewidth]{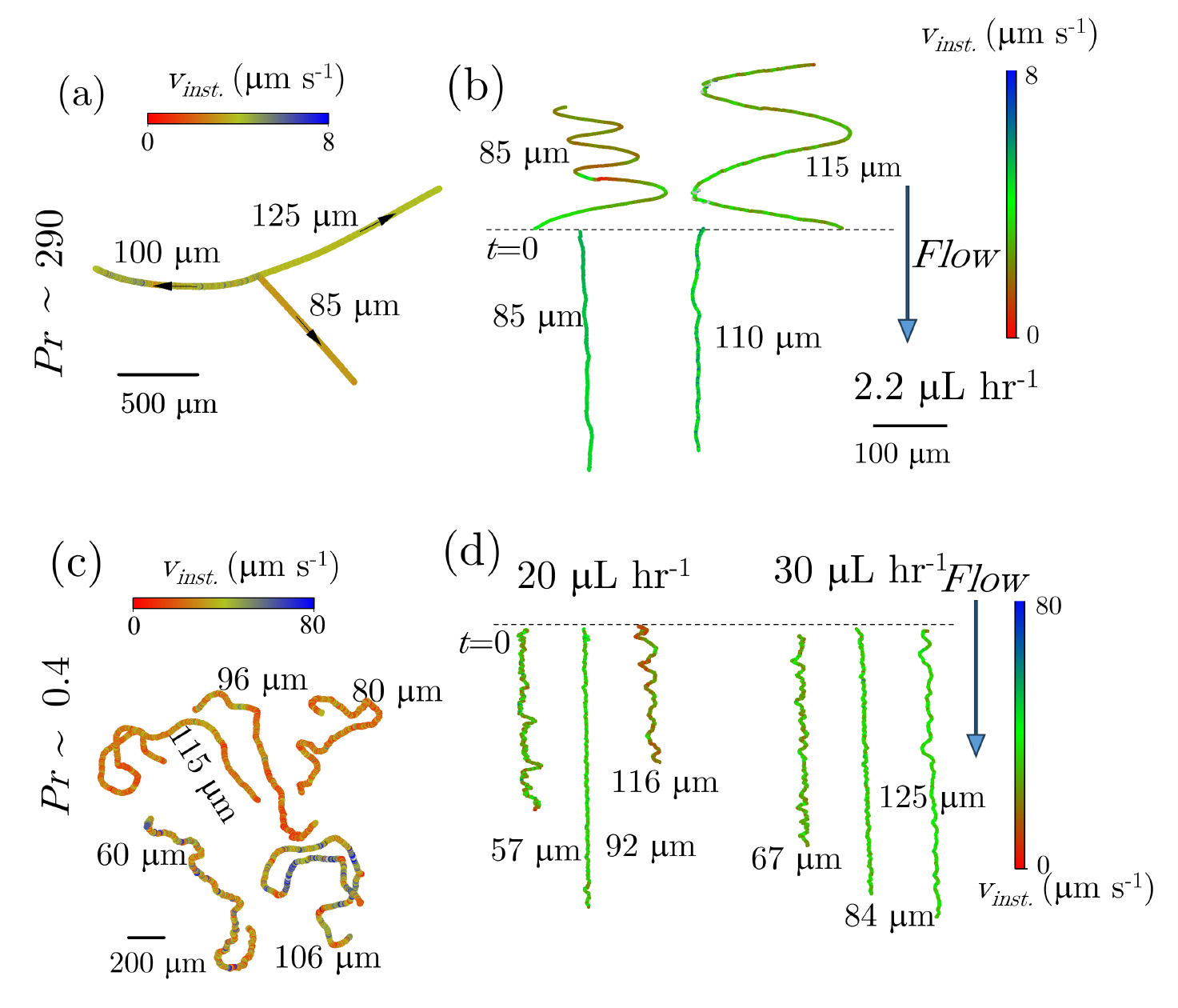}
    \caption{Representative trajectories for active droplets in TTAB aqueous solution doped with 8000 kDa PEO, demonstrating (a) persistent 2D $x$-$y$ motion in quiescent environment (duration $300$s) (b) in external flow at 2.2 $\mu$Lhr$^{-1}$. Representative trajectories for active droplets in TTAB aqueous solution doped with glycerol demonstrating (c) jittery 2D $x$-$y$ motion in quiescent environment (duration $120$s) (d) in external flow at 20 and 30 $\mu$Lhr$^{-1}$. }
    \label{figure6}
\end{figure}
%%%%%%%%%%%%%%%%%%%%%%%%%%%%%%%%%%%%%%%%%%%%%%%%%%%%%%%%%%%%%%%%%%%%%%%%%%%%%%%%%%%%%%%%%%%%%%%%%%%%%%

We next investigate the rheotactic response of the active droplets in 6~wt.\% aqueous TTAB solution containing either a macromolecular solute, high-molecular-weight polyethylene oxide (PEO, $M_w = 8000$~kDa) at 1~wt.\%, or a molecular solute, glycerol at 80~wt.\%. We first perform experiments under quiescent conditions in a quasi-2D optical cell, tracking a few droplets of different sizes. As shown by the representative trajectories in figure~\ref{figure6}(a), droplets in the 8000~kDa PEO solution swim persistently over long durations, whereas droplets in the glycerol solution exhibit jittery motion (figure~\ref{figure6}(c)). This marked contrast is consistent with previous reports \citep{dwivedi2023mode}, which attributed it to the low P\'eclet number ($Pe$) of the droplets in the high-$M_w$ PEO solution as compared to the high $Pe$ in the glycerol solution. On being subjected to external flow of varying strength in glass capillaries, droplets in the high-$M_w$ PEO solution responded similarly to the persistent droplets in the 1.5~wt.\% aqueous TTAB solution without additives: they migrated upstream at low to moderate flow rates, depending on their initial orientation  (see figure \ref{figure6}(b)), and drifted downstream at high flow rates regardless of their size. In contrast, droplets in the glycerol solution, due to their low persistence owing to inherent jittery dynamics, drifted downstream at all flow rates, irrespective of their size  (see figure \ref{figure6}(d)).

\subsection{Phase Diagram}

\begin{figure}
    \centering
    \includegraphics[scale=0.55]{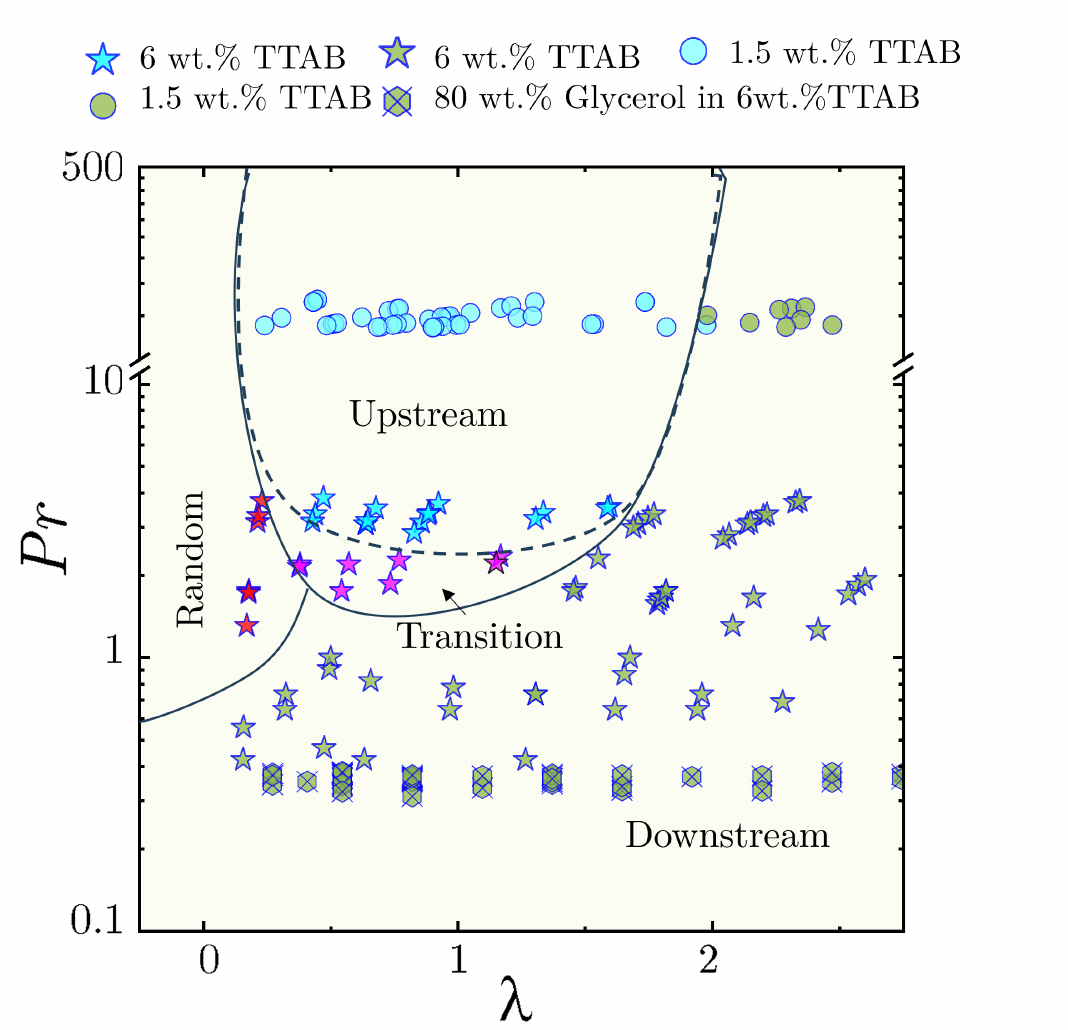}
    \caption{Phase diagram demonstrating the role of persistence number ($Pr$) and relative flow strength ($\lambda$) on the rheotactic response of droplets. \text{Cyan} $\rightarrow$ \text{Upstream}, \quad
\text{Red} $\rightarrow$ \text{Random}, \quad
\text{Magenta} $\rightarrow$ \text{Transition}, \quad
\text{Light Green} $\rightarrow$ \text{Downstream}. The solid and the dashed lines represent the guidelines demarcating different rheotactic responses. }
    \label{figure7}
\end{figure}
%%%%%%%%%%%%%%%%%%%%%%%%%%%%%%%%%%%%%%%%%%%%%%%%%%%%%%

Taken together, these observations of active droplets in aqueous TTAB solutions, with and without additives, show that droplet persistence plays a critical role in governing the rheotactic response. The imposed flow, characterized by the shear rate $\dot{\gamma} = v_f/a$, perturbs the chemical field surrounding the droplet, where $v_f$ is the average flow speed $v_f = \dfrac{Q}{A}$. Depending on the flow strength, this perturbation reorients the chemical field, causing the droplet to align its self-propulsion direction against the imposed flow, much like a weather-vane, thereby enabling upstream migration. 
This flow-induced alignment is opposed by the intrinsic orientational fluctuations of the droplet, characterized by the persistence number $Pr$. To elucidate this competition, we construct a phase diagram for the various cases with $\lambda = \dfrac{\dot{\gamma}a}{v_0}$ on the abscissa and $Pr$ on the ordinate (figure~\ref{figure7}). Here, $v_0$ is the intrinsic droplet speed in quiescent medium.

The phase diagram strongly conveys that below a critical $Pr$, due to their faster re-orientation tendency, droplets never swim upstream; they either remain unaffected by the external flow or are consistently advected downstream. As $Pr$ increases, the tendency for re-orientation becomes modest, and the droplets begin to reorient and migrate upstream. However, this tendency is only limited to an intermediate range of flow-rates. For weaker flows (i.e., small $\lambda$), droplets continue to perform random motion, and for stronger flows (i.e., large $\lambda$), they are forced to drift downstream. However, at sufficiently high persistence, the tendency of droplets to reorient in response to the external flow decreases significantly. Consequently, only those droplets that are initially aligned against the flow direction are able to migrate upstream, while the others fail to do so. A careful examination, shown in figure ~\ref{figure4}, suggests that the enhanced persistence at higher $Pr$ substantially increases the time required for a droplet to reorient and subsequently initiate upstream migration. As a result, reorientation events for most droplets occur on timescales longer than the duration of observation.

To the best of our knowledge, a universal phase diagram taking into account the competition between the imposed flow strength and the microswimmer persistence within a single framework for rheotaxis has not been previously reported. Nevertheless, signatures of such a competition are discernible across a range of biological and artificial microswimmers. Chirality-induced bacterial rheotaxis exhibits multiple shear-rate-dependent transitions, including a critical shear rate for the onset of upstream swimming and a saturation of reorientation at high shear rates arising from the marginal stability of a fixed point \cite{jing2020chirality}. Mammalian sperm displays a non-monotonic, optimal-shear response to upstream rectification, bounded by minimum and maximum threshold shear rates beyond which rheotaxis is lost ~\cite{bukatin2015bimodal, kantsler2014rheotaxis, tung2015emergence}. Similarly, for catalytic Janus microswimmers, phase-portrait analyses show that stable attractors supporting upstream migration persist at moderate flow strengths but vanish altogether beyond a critical flow strength, giving way to continuous reorientation ~\cite{uspal2015rheotaxis}; gold-platinum Janus rods show comparable competition between an internal structural asymmetry parameter and the external shear strength ~\cite{brosseau2019relating}. However, in each of these systems, persistence is fixed by the intrinsic biological or structural constraints and is not readily tunable, so prior studies have largely probed variation only along the shear-rate axis at an effectively constant persistence number. Active droplets offer a distinct advantage in this regard: their persistence can be systematically varied—for example, through varying surfactant concentration and introducing polymer/glycerol additives —independent of the external flow, allowing us to construct the full two-dimensional persistence–shear-rate phase diagram presented here, rather than a single fixed-persistence slice through it. This positions active droplets as a uniquely well-suited model system for elucidating the generic role of persistence in rheotaxis.

\subsection{Efficiency of Rheotaxis}
\begin{figure}
    \centering
    \includegraphics[scale=0.6]{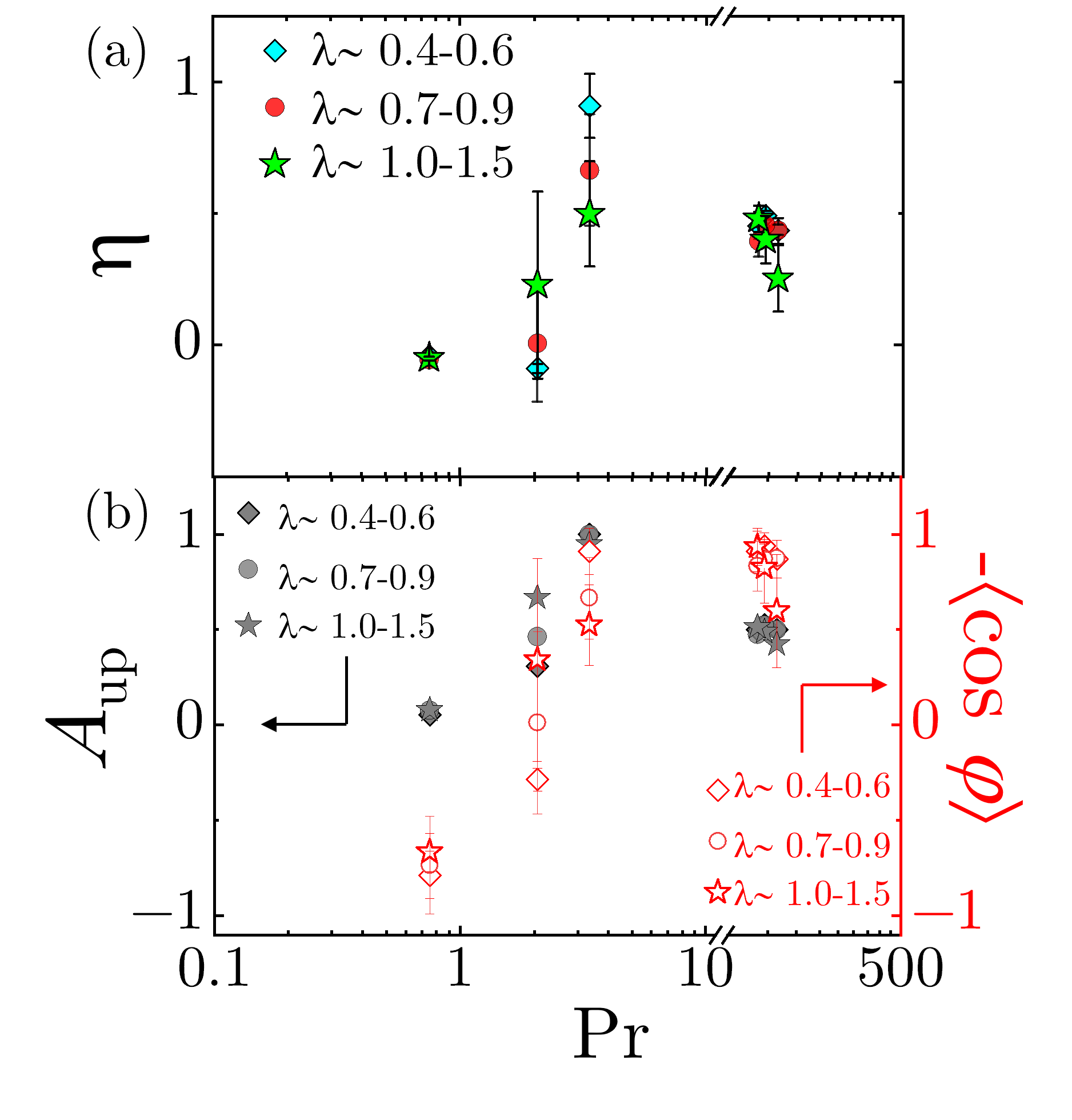}
    \caption{Variation of upstream rheotaxis efficiency $\eta$ vs persistence number $Pr$ of the droplets at varying flow strengths $\lambda$.}
    \label{figure8}
\end{figure}

The observations in the previous section indicate that droplets at moderate $Pr$ reorient upstream more readily and therefore migrate upstream more consistently, whereas droplets at the higher $Pr$ reorient less readily, but those that do reorient migrate upstream more persistently. Quantifying the efficiency of upstream migration therefore requires two complementary metrics. First, $\cos\varphi = \dfrac{\mathbf{v}_d \cdot \mathbf{v}_f}{|\mathbf{v}_d||\mathbf{v}_f|}$, characterizes the instantaneous alignment of the droplet velocity relative to the flow, with $\cos\varphi < 0$ corresponding to upstream migration and $\cos\varphi > 0$ to downstream drift. Second, $A_{up} = \int_{\pi/2}^{\pi} P(\varphi)\,d\varphi$, given by the area under the $P(\varphi)$ curve over the upstream range, captures the overall probability of upstream migration. Combining the two yields an upstream rheotaxis efficiency, $\eta = -\int_{\pi/2}^{\pi} P(\varphi)\, d\varphi \langle \cos\varphi \rangle$, which accounts for both the likelihood of upstream orientation and the degree of alignment achieved, where $\langle \rangle$ represents both the ensemble and time average. Figure~\ref{figure8} shows the variation of $\eta$ with $Pr$ for different values of $\lambda$. For droplets with low $Pr$, downstream drift at all flow rates gives $A_{up} \approx 0$, and hence $\eta \approx 0$. In contrast, droplets at moderate and high $Pr$ exhibit higher efficiencies, with $\eta \approx 1$ and $0.5$, respectively. Although high-$Pr$ droplets exhibit a larger $\langle \cos\varphi \rangle_{up}$, reflecting their more persistent upstream motion, their overall $\eta$ is lower than that of moderate-$Pr$ droplets. This is because their weaker propensity for upstream reorientation results in a smaller $A_{up}$.
 
%%%%%%%%%%%%%%%%%%%%%%%%%%%%%%%%%%%%%%%%%%%%%%%%
%%%%%%%%%%%%%%%%%%%%%%%%%%%%%%%%%%%%%%%%%%%%%%%%%%%%%%
\subsection{Oscillations in upstream migration}
%%%%%%%%%%%%%%%%%%%%%%%%%%%%%%%%%%%%%%%%%%%%%%%%
\begin{figure*}
    \centering
    \includegraphics[scale=0.8]{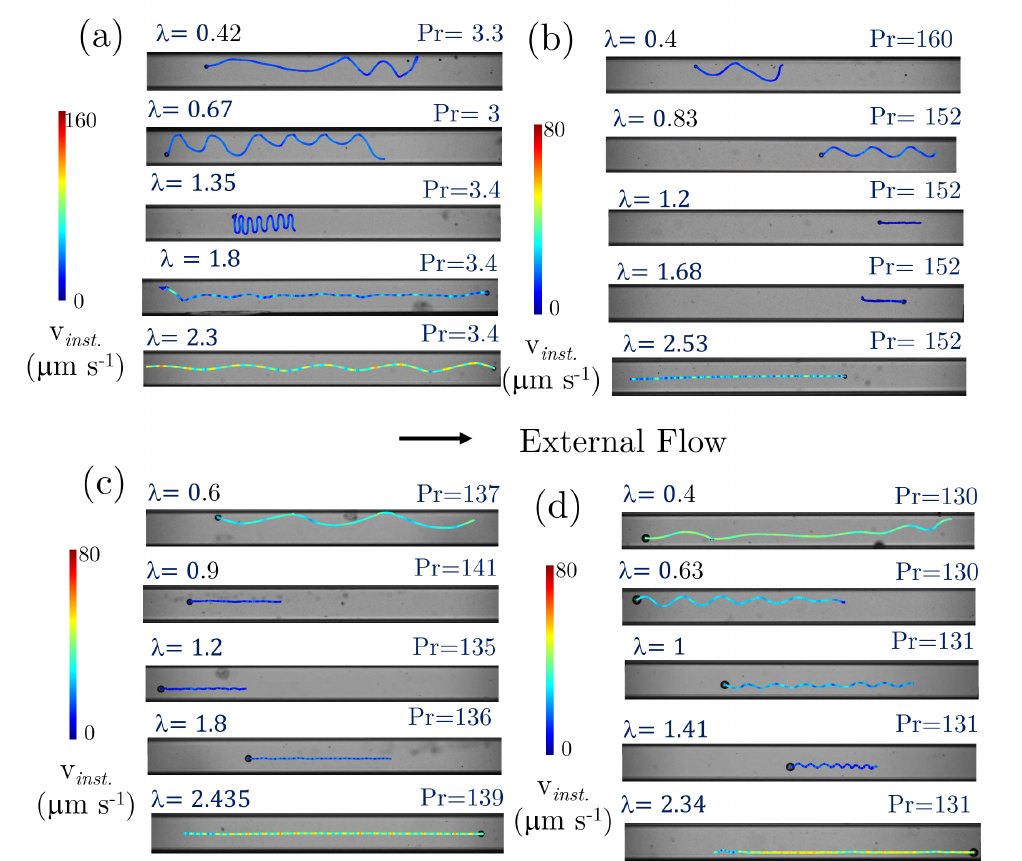}
    \caption{Optical micrographs depicting oscillating trajectories of active 5CB droplets during upstream and downstream migration under the influence of external flow.}
    \label{figure9}
\end{figure*}
%%%%%%%%%%%%%%%%%%%%%%%%%%%%%%%%%%%%%%%%%%%%%%%%%%%%%%
%%%%%%%%%%%%%%%%%%%%%%%%%%%%%%%%%%%%%%%%%%%%%%%%
\begin{figure*}[t]
   \centering
  \includegraphics[width=\linewidth]{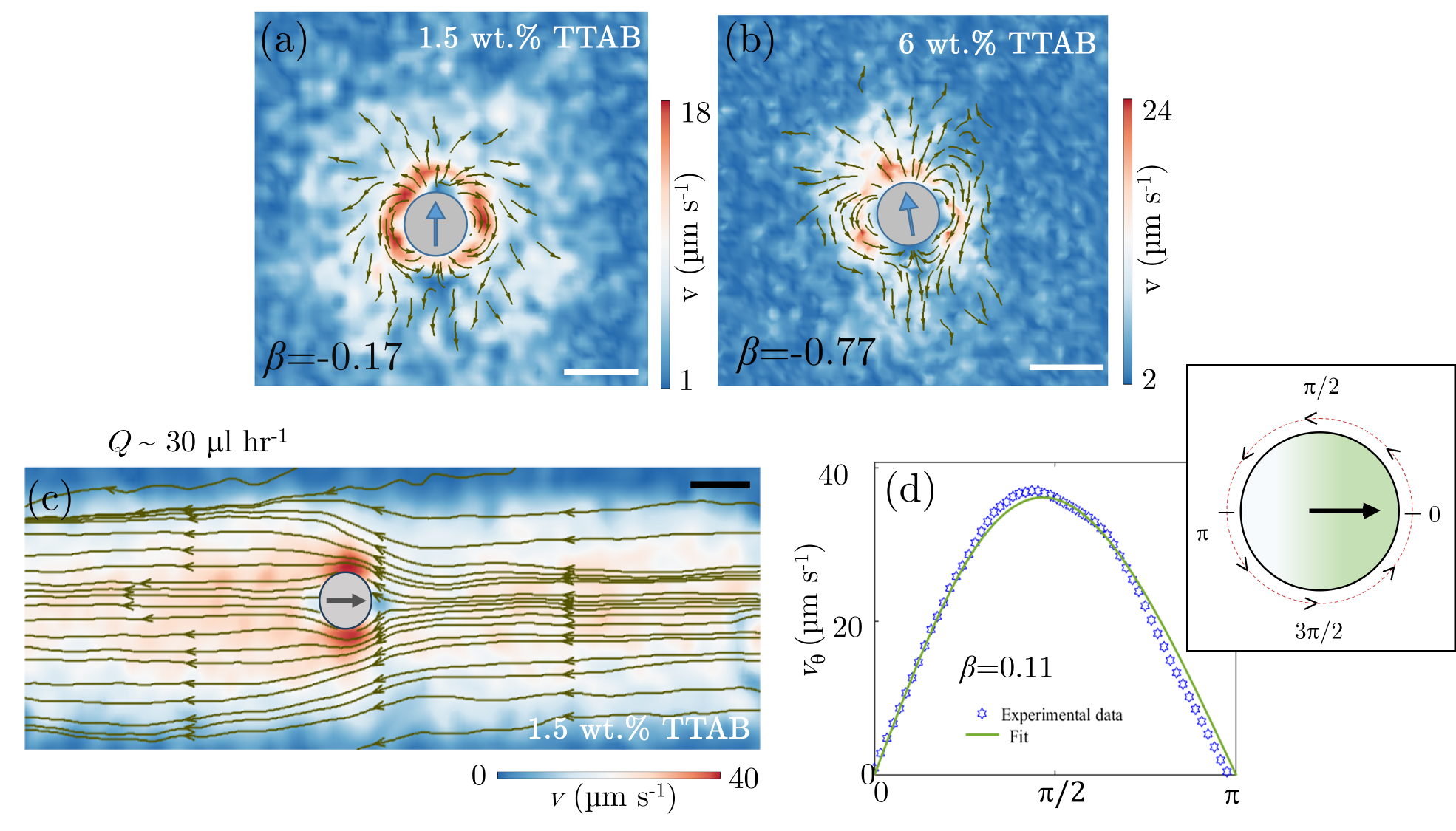}
\caption{\small Flow field characterization in the quasi-2D setup for (a) 6 wt.\% TTAB and (b) 1.5 wt.\% TTAB aqueous solutions. (c) shows the flow field obtained from PIV measurements inside the capillary for for 1.5 wt.\% TTAB at a flow rate of \(30\,\mu\mathrm{L\,h^{-1}}\) (d) presents the estimated value of \(\beta\) obtained by applying the squirmer model under the imposed flow conditions. Scale bars  correspond to 100 $\mu$m. }
\label{figure10}
\end{figure*}
%%%%%%%%%%%%%%%%%%%%%%%%%%%%%%%%%%%%%%%%%%%%%%%
In the absence of flow within the capillary, for high $Pr$ active droplets predominantly swim along straight trajectories along the side-wall, a behavior observed across all droplet sizes examined (see supporting figure S2(a)). Upon the introduction of flow, flow-induced vorticity is known to drive droplets away from the wall during their up-stream migration, giving rise to oscillatory motion \cite{zottl2012nonlinear}. Furthermore, the flow is weaker near the wall and becomes progressively stronger toward the centerline. This spatial variation in flow intensity distorts the chemical field non-uniformly, even though the field would otherwise be isotropic about the propulsion axis. This distortion can, in turn, generate an additional vorticity $\omega_c$  (see the schematic in figure ~S2(b)) which tends to push the droplet away from the wall. Consequently, the flow-induced vorticity and the chemically induced vorticity, both act together to drive the droplet away from the wall during upstream swimming.

In our experiments, droplets exhibited two broad categories of oscillatory behavior during upstream migration. In \textit{Type A: centerline swinging oscillations}, observed predominantly for droplets with high persistence, the droplets migrated upstream while oscillating about the channel centerline (see figure \ref{figure9}. They periodically deviated toward either wall, though not necessarily reaching it, before being restored toward the center. In contrast, in \textit{Type B: off-center, near-wall tumbling oscillations}, the droplets periodically departed from a wall, moved partway toward the centerline, and then returned to the same wall. In both cases, the oscillation wavelength decreased with increasing flow rate, and beyond a critical flow rate, which depended on droplet persistence, the droplets drifted downstream. Notably, channel-wide symmetric oscillations were not observed under these conditions. However, conducting experiments with larger droplets  in  presence of PEO at 1 wt.\%  (250--350~$\mu$m) did reveal channel-wide oscillations during upstream migration (figure~S3). In these experiments, the ratio of droplet size to capillary width was comparable to that studied by \citet{dey2022oscillatory}. This suggests that the oscillatory behavior reported here cannot be attributed solely to the wall-induced hydrodynamic interactions described by \citet{dey2022oscillatory}. Instead, it is likely influenced by additional factors, including nemato-elastic contributions, as reported by \citet{dwivedi2021rheotaxis}, and chemical interactions with the channel wall.

We now turn to the origin of the two oscillation types. In the far field, a microswimmer oriented parallel to a wall is hydrodynamically attracted to it if it is a pusher and repelled if it is a puller~\cite{berke2008hydrodynamic,lauga2009hydrodynamics}. A pusher draws fluid inward along its equator and is therefore pulled toward the wall, whereas a puller expels fluid along its equator and is pushed away from it. Type~B oscillations, in which droplets tumble close to the wall and repeatedly return to the same wall, are thus consistent with a pusher swimming mode. Type~A oscillations, by contrast, are characterized by droplets migrating toward the centerline while maintaining a finite separation from the sidewalls. Such persistent wall avoidance is inconsistent with the flow field of a pusher, which would favor wall attraction, and instead suggests a transition in swimming mode from pusher to puller. To verify this, we first characterized the swimming mode of freely swimming droplets ($a \approx 110~\mu$m) in a quasi-2D cell filled with aqueous TTAB solutions at 6~wt\% and 1.5~wt\%. The tangential interfacial velocity, measured by PIV, was fitted with the first two squirmer modes (figure~\ref{figure10}(a,b)) to obtain the squirmer parameter $\beta$, which quantifies the pusher or puller strength. Reducing the TTAB concentration from 6~wt\% to 1.5~wt\% increased $\beta$ from $-0.77$ to $-0.17$, indicating that lower surfactant concentrations shift the droplets toward a weaker pusher mode. We then determined the swimming mode of a droplet ($a \approx 112~\mu$m) in 1.5~wt\% TTAB migrating upstream in the capillary under an imposed flow rate of $Q \approx 30~\mu\mathrm{L\,h^{-1}}$ (figure~\ref{figure10}(c)). Although the resulting streamlines do not clearly display the characteristic features of either a pusher or a puller, the fitted squirmer modes (figure~\ref{figure10}(d)) show that the droplet effectively swims as a weak puller, with $\beta \approx 0.11$. This change in the sign of $\beta$, from negative in the quiescent quasi-2D cell to positive during upstream navigation in the capillary, supports the hypothesis that droplets exhibiting Type~A oscillations swim in a puller mode. A puller mode accounts both for their higher persistence and for their sustained separation from the sidewalls, and is consistent with numerical studies showing that centerline swimming is an unstable fixed point for pushers~\cite{zottl2012nonlinear,dey2022oscillatory}. Repulsive chemical interactions with the sidewalls, which are expected to dominate for pullers~\cite{dwivedi2025chemical}, further reinforce this separation. Because these droplets remain farther from the channel walls, they exhibit smaller oscillation amplitudes than droplets in the low-persistence regime, which approach the walls more closely. At higher $\lambda$, when droplets swim downstream, or at higher $Pr$ when they are initially oriented downstream even at lower $\lambda$, the flow-induced vorticity, together with the chemically induced rotation balancing eachother, which drives the droplet along the wall (see the schematic in Supplementary figure~S2 (b)). Consequently, the droplet translates along the wall without appreciable oscillation.

\section{Conclusion}
In this work, we investigated the rheotactic response of micron-sized active 5CB oil droplets in aqueous TTAB solutions over a range of surfactant concentrations, droplet sizes, and molecular (glycerol) and macromolecular (PEO) additives, which together provide droplets of varying persistence. We identified droplet persistence, quantified by the persistence number $Pr$, as the key parameter governing the transition between distinct rheotactic regimes. Regardless of their persistence length, droplets swim largely unperturbed under weak flow conditions, whereas at sufficiently high flow rates they are advected downstream as the imposed flow overwhelms their self-propulsion. At intermediate flow rates, however, we find that droplets with moderate persistence exhibit the most robust upstream rheotaxis by actively reorienting and swimming against the imposed flow. This behavior contrasts sharply with droplets of higher persistence, which maintain their original direction of motion for longer durations and undergo the flow-induced re-orientation later manifesting an initial-orientation-dependent response: droplets pre-aligned upstream successfully swim upstream, while those pre-aligned downstream fail to reorient and are instead advected downstream. Droplets with lower persistence fail to demonstrate rheotactic response and are readily advected downstream  at all flow-rates. We attribute this behavior to the competition between reorientation timescale set by persistence and advective timescale set by flow strength and overall behavior is beautifully captured by $Pr$ vs $\lambda$ phase space.  

These findings advance our understanding of the fundamental physical principles governing rheotaxis in self-propelled droplets and provide a framework for interpreting similar behavior in biological microswimmers navigating complex, flow-laden environments such as bodily conduits. More broadly, our results underscore the importance of persistence  as a critical control parameter in active matter systems subjected to external flow.These active droplets therefore constitute an ideal model system for systematically tuning persistence, a capability that is difficult to realize in most other active colloidal systems such as Janus particles because persistence is intrinsically coupled to particle size and environmental conditions. Through careful manipulation of their dynamics, we were able to investigate a wide spectrum of persistence numbers while maintaining the same underlying 5CB–TTAB chemistry. These findings may guide future studies exploring the potential of biocompatible active droplets for targeted drug delivery applications.

Given the role of upstream rheotaxis in microbial contamination of biomedical devices and infection of internal organs, these insights may inform strategies for designing surface coatings or flow geometries that exploit persistence-dependent thresholds to prevent upstream microbial migration or engineering synthetic microswimmers for targeted drug delivery against physiological flows. Future work should address how persistence can be independently tuned from propulsion speed in this droplet system, the role of droplet size and interfacial chemistry in setting the persistence-dependent thresholds identified here, or whether the orientation-dependent regime persists under more complex, time-varying flow conditions relevant to physiological settings.
\\
\section*{Supplementary Material}
Figure S1-S3, Table S1.
\\
\begin{acknowledgments}
The authors acknowledge the funding received from the Science and Engineering Research Board (Grant Nos. CRG/2023/000401) and from the Department of Chemicals and Fertilizers grant (PC-II-25014/3/2022-PC II-CPC; FTS: 3019123).
\end{acknowledgments}

\section*{Author Declarations}
\subsection*{Conflicts of Interest}
The authors have no conflicts to disclose.

\subsection*{Author Contributions}
R.M. led the conceptualization of the study and supervised the project. S.A. performed the experiments, and led the formal analysis and visualization, with contributions from R.G. P.K and S.C., S.A., D.P. and R.M. wrote the paper. All authors reviewed the manuscript.

\section*{Data Availability Statement}
The data that support the findings of this study are available from the corresponding author upon reasonable request.

\section*{References}
\bibliography{Reference}

%\begin{singlespace}

\clearpage
\onecolumngrid          % if using revtex
\setcounter{figure}{0}

\renewcommand{\thefigure}{S\arabic{figure}}

\section*{Supporting Information}

\begin{figure*}[h]
\centerline{\includegraphics[width=19cm]{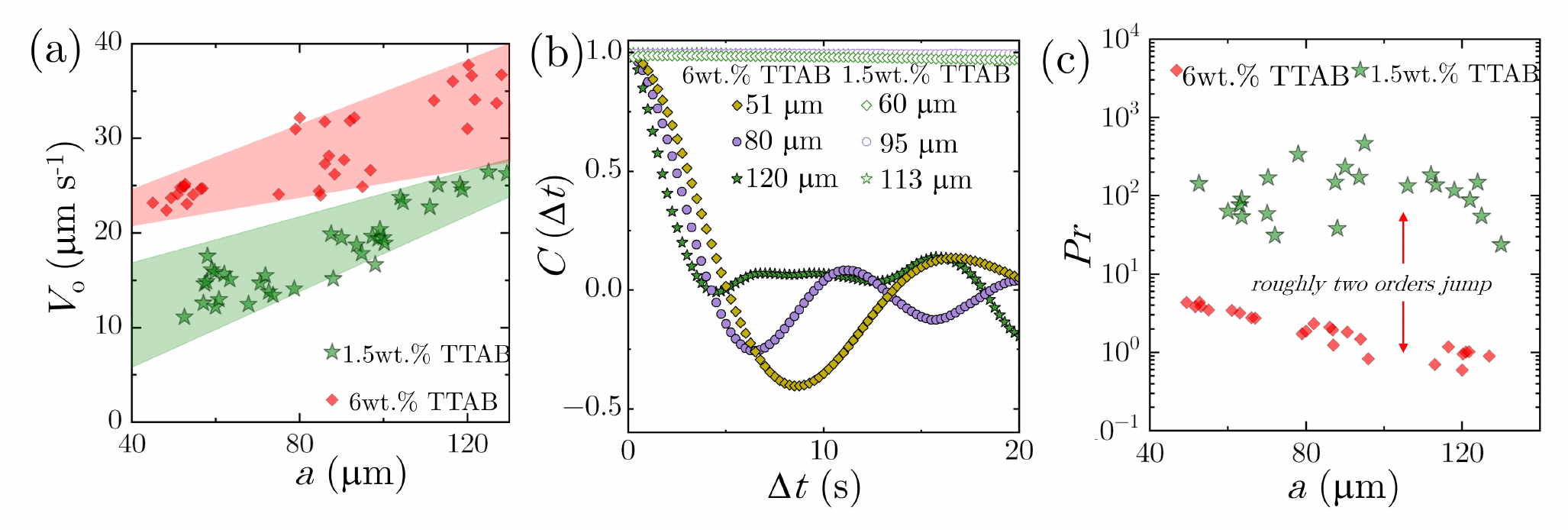}}
\linespread{1.0}
\caption{\small (a) Variation of average speed ($v_0$) with droplet size $a$ and TTAB concentration (b) Normalized VACF with time and size of the droplet in 6wt.\% TTAB and 1.5wt.\% TTAB. (c) $Pr$ as a function of droplet diameter $a$ in 6wt.\% TTAB and 1.5wt.\% TTAB.}
\label{4}
\end{figure*}

\begin{figure*}
\centerline{\includegraphics[width=10cm]{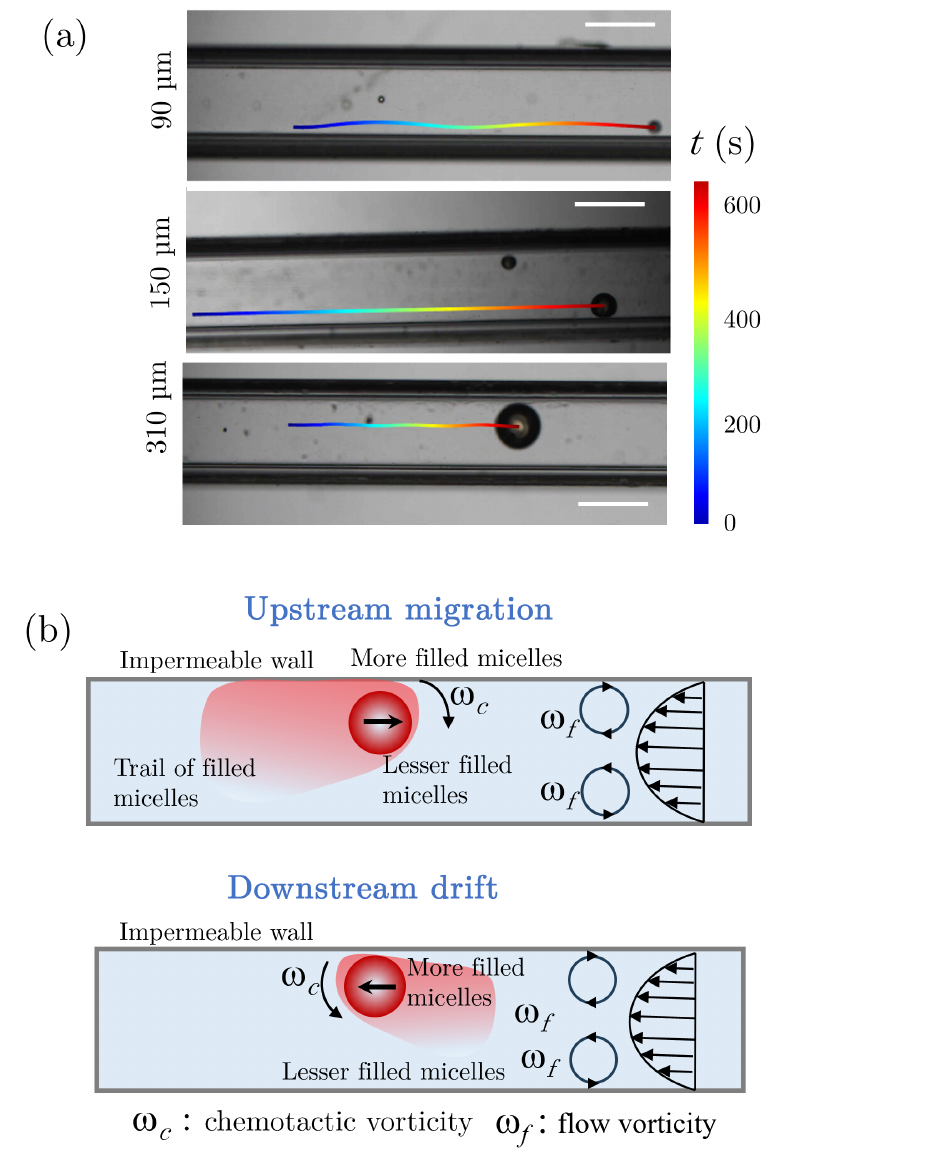}}
\linespread{0.5}
\caption{\small Droplet trajectories in the absence of flow with PEO as additive and  the qualitative explanation for the characteristic motion of droplets in both upstream rheotaxis and downstream drift.}
\label{4}
\end{figure*}

\begin{figure}[h]
\centerline{\includegraphics[width=15cm]{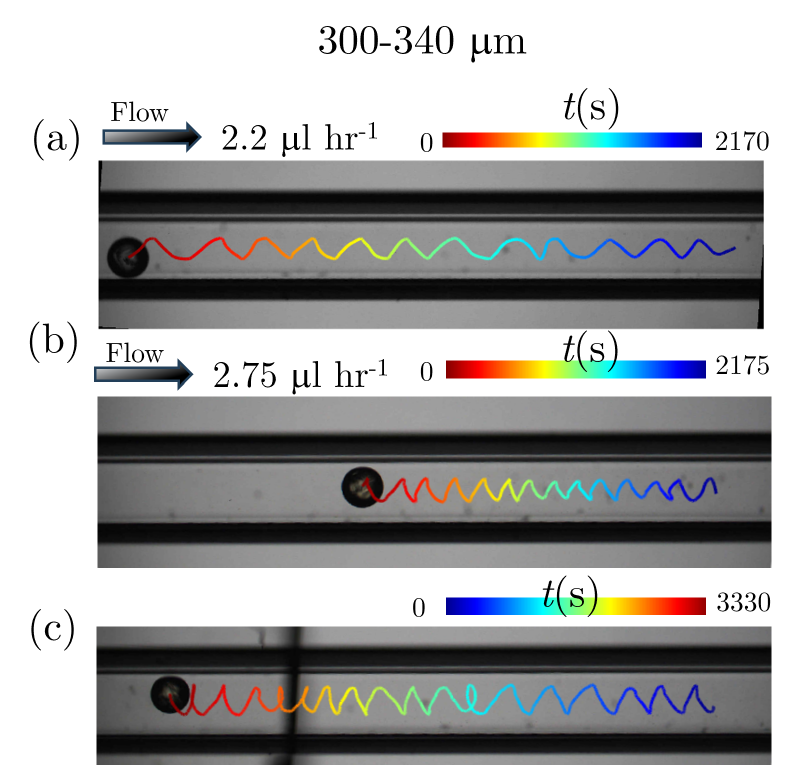}}
\linespread{1.0}
\caption{\small Droplets performing wall induced oscillatory upstream rheotaxis for the sizes marginally smaller than the capillary width in aqueous 6 wt.\% TTAB solution with PEO as an additive at 1wt.\% concentration}

\label{4}
\end{figure}

\begin{table*}[h]
\centering
\caption{\fontsize{12}{1}\selectfont Experimental parameters of active droplets.}
\label{tab:parameters}
\vspace{15pt}
\fontsize{0.3}{1}\selectfont
\setlength{\tabcolsep}{6pt}
\renewcommand{\arraystretch}{6}

\resizebox{\textwidth}{!}{%
\begin{tabular}{c c c c c c c}
$\mathit{C}_{\mathrm{TTAB}}$ & Additive & $a$ & $\tau_r$ &
$\langle v\rangle$ & $L_p$ & Pr\\
(wt.\%) & Solute & ($\mu$m) & (s) &
($\mu$m s$^{-1}$) & ($\mu$m) &\\
\hline

6 & None & 49.4 & 8.4 & 25.6 & 215.3 & 4.4 \\
6 & None & 51.6 & 7.5 & 26.5 & 198.8 & 3.9 \\
6 & None & 52.7 & 8.7 & 26.7 & 230.9 & 4.4 \\
6 & None & 53.1 & 8.2 & 25.1 & 205.9 & 3.9 \\
6 & None & 55.0 & 5.5 & 34.7 & 192.5 & 3.5 \\
6 & None & 61.0 & 5.6 & 37.6 & 209.6 & 3.4 \\
6 & None & 63.0 & 5.2 & 38.5 & 200.5 & 3.2 \\
6 & None & 66.0 & 4.6 & 40.3 & 183.4 & 2.8 \\
6 & None & 67.0 & 4.7 & 39.3 & 184.0 & 2.7 \\
6 & None & 79.0 & 4.0 & 34.6 & 137.0 & 1.7 \\
6 & None & 80.0 & 4.1 & 36.6 & 149.9 & 1.9 \\
6 & None & 82.0 & 4.4 & 43.1 & 190.8 & 2.3 \\
6 & None & 86.1 & 5.2 & 35.0 & 180.6 & 2.1 \\
6 & None & 86.9 & 4.2 & 40.6 & 169.0 & 1.9 \\
6 & None & 87.0 & 3.3 & 32.5 & 108.2 & 1.2 \\
6 & None & 90.6 & 4.4 & 37.1 & 165.0 & 1.8 \\
6 & None & 94.0 & 3.2 & 43.0 & 139.3 & 1.5 \\
6 & None & 96.0 & 2.6 & 30.7 & 79.9 & 0.8 \\
6 & None & 113.0 & 2.0 & 38.7 & 79.2 & 0.7 \\
6 & None & 116.5 & 3.5 & 39.0 & 137.8 & 1.2 \\
6 & None & 120.0 & 2.0 & 35.7 & 71.3 & 0.6 \\
6 & None & 120.3 & 2.8 & 41.1 & 115.2 & 1.0 \\
6 & None & 121.0 & 3.0 & 40.6 & 121.8 & 1.0 \\
6 & None & 121.8 & 3.2 & 38.3 & 124.1 & 1.0 \\
6 & None & 127.0 & 3.0 & 37.7 & 114.2 & 0.9 \\

1.5 & None & 52.5 & 714.3 & 10.4 & 7450.8 & 141.9 \\
1.5 & None & 60.0 & 263.2 & 14.4 & 3781.1 & 63.0 \\
1.5 & None & 63.0 & 303.0 & 15.9 & 4816.0 & 76.4 \\
1.5 & None & 63.5 & 346.0 & 16.6 & 5739.6 & 90.4 \\
1.5 & None & 63.5 & 227.3 & 15.0 & 3403.2 & 53.6 \\
1.5 & None & 70.0 & 333.3 & 12.4 & 4129.1 & 59.0 \\
1.5 & None & 70.2 & 833.3 & 14.2 & 11873.2 & 169.1 \\
1.5 & None & 72.0 & 169.5 & 13.2 & 2241.9 & 31.1 \\
1.5 & None & 78.0 & 2000.0 & 13.1 & 26273.6 & 336.8 \\
1.5 & None & 87.5 & 666.7 & 19.6 & 13038.1 & 149.0 \\
1.5 & None & 88.0 & 185.2 & 18.1 & 3358.1 & 38.2 \\
1.5 & None & 90.0 & 1071.6 & 19.4 & 20768.8 & 230.8 \\
1.5 & None & 93.6 & 814.3 & 19.8 & 16098.3 & 172.0 \\
1.5 & None & 95.0 & 2222.2 & 20.0 & 44435.0 & 467.7 \\
1.5 & None & 106.0 & 601.7 & 23.6 & 14186.5 & 133.8 \\
1.5 & None & 112.0 & 860.6 & 24.0 & 20691.5 & 184.7 \\
1.5 & None & 113.3 & 677.0 & 23.0 & 15561.9 & 137.4 \\
1.5 & None & 118.0 & 1000.0 & 13.7 & 13701.0 & 116.1 \\
1.5 & None & 122.0 & 409.8 & 26.2 & 10727.1 & 87.9 \\
1.5 & None & 124.0 & 704.7 & 26.0 & 18294.3 & 147.5 \\
1.5 & None & 125.0 & 263.2 & 26.1 & 6860.3 & 54.9 \\
1.5 & None & 130.0 & 116.4 & 26.4 & 3072.6 & 23.6 \\

\end{tabular}%
}
\end{table*}

\clearpage
\newpage

\end{document}